\documentclass[journal]{IEEEtran}
\IEEEoverridecommandlockouts
\usepackage{cite}
\usepackage{amsmath,amssymb,amsfonts}
\usepackage{algpseudocode}
\usepackage{graphicx}
\usepackage{textcomp}
\usepackage{xcolor}
\usepackage{caption}
\usepackage{float}
\usepackage{algorithm}
\usepackage{stfloats}
\usepackage{breqn}
\usepackage{placeins}

\def\BibTeX{{\rm B\kern-.05em{\sc i\kern-.025em b}\kern-.08em
    T\kern-.1667em\lower.7ex\hbox{E}\kern-.125emX}}

\begin{document}

\title{Robust Post-Quantum Watermarking for Diffusion Models Using Tree-Ring Latent Embedding}

\author{Khushi~Dixit\IEEEauthorrefmark{1},
       Siba~Sundar~Panda\IEEEauthorrefmark{1},
       Vishakha~Bhandari\IEEEauthorrefmark{1},
        Vinsha~Shaik,
        and~Priyanka~Singh%
\thanks{\protect\IEEEauthorrefmark{1}\textit{Equal contribution: Khushi Dixit, Siba Sundar Panda, and Vishakha Bhandari contributed equally to this work and share co-first authorship.}}%
        }

\maketitle

\begin{abstract}
Generative AI has advanced rapidly in recent years, enabling the production of highly realistic images across many domains. While this brings clear benefits for creative and scientific applications, it also introduces serious concerns regarding content ownership, authenticity, and misuse. Verifying and protecting AI-generated images has therefore become an increasingly critical requirement.

To address these challenges, this paper proposes a Post-Quantum Secure In-Generation Watermarking framework for diffusion-based image synthesis. Unlike traditional post-processing watermarking, the proposed method embeds the watermark during the image generation process itself, providing stronger protection against a wide range of attacks.

The framework employs Discrete Cosine Transform (DCT) to encode the watermark in a stable frequency domain representation. Reed--Solomon Error Correction Coding (ECC) is applied to generate an integrity code for the watermark payload, which is verified at extraction time to confirm correctness. The watermark data is further encrypted using ML-KEM-768, providing security against both classical and quantum adversaries.

The encrypted watermark bits are embedded into the Fourier domain of the diffusion model latent using a differential tree-ring strategy. Each bit is encoded by comparing a signal group of frequency-domain pixels against a reference group, enabling fully blind extraction using only a secret key. Experimental results demonstrate that the proposed method achieves PSNR values up to 41.67~dB and SSIM of 0.97, confirming high visual imperceptibility. The method also achieves low bit error rates and consistent ECC verification pass rates across a range of signal processing and geometric attacks, demonstrating reliable payload extraction and ownership authentication.
\end{abstract}

\begin{IEEEkeywords}
Diffusion models, generative AI, digital image watermarking, post-quantum cryptography, ML-KEM, tree-ring watermarking, robustness, content authentication.
\end{IEEEkeywords}

\section{Introduction}

Generative AI has transformed how digital content is created, distributed, and consumed~\cite{rombach2022ldm,goodfellow2014gan,cao2023aigc}. Modern generative models produce images, videos, and artworks that are nearly indistinguishable from authentic media~\cite{cao2023aigc,liu2025deepfake}. While these technologies offer significant opportunities in design, entertainment, and scientific visualization, they raise serious concerns about digital ownership, copyright, and content authenticity~\cite{zhao2024proactive,mirsky2021deepfakes}. The ease with which AI-generated media can be copied, altered, and redistributed makes determining the original source of digital assets increasingly difficult~\cite{zhao2024proactive,mirsky2021deepfakes,liu2025unmasking}.

Diffusion-based generative models have been a primary driver of this shift, substantially increasing the volume of synthetic media in circulation~\cite{ho2020ddpm}. These models generate images through an iterative denoising process, beginning from random noise and progressively producing high-quality visual content~\cite{ho2020ddpm,sohldickstein2015diffusion}. The same properties that make diffusion models effective also create opportunities for misuse, including generation of misleading content, replication of copyrighted works, and distribution of manipulated media without attribution. Ensuring traceability and ownership verification for AI-generated images is therefore a critical challenge in modern digital ecosystems~\cite{weng2025detection}.

Digital Image Watermarking (DIW) addresses this problem by embedding imperceptible authentication data directly into multimedia content~\cite{cox2007book,zhu2025survey}. A watermark is a hidden signal embedded within an image that can be detected and verified without significantly affecting visual quality~\cite{cox2007book,zhu2025survey}. Among available watermarking approaches, transform-domain techniques have proven most effective for achieving robustness against common image processing operations~\cite{ariatmanto2022dct,wan2022survey}. DCT-based methods embed watermark information in the frequency domain rather than in pixel values, improving resistance against compression, filtering, and noise~\cite{ariatmanto2022dct,wan2022survey}. Error correction coding can additionally be applied to generate a reference codeword used to verify payload integrity during extraction~\cite{wan2022survey}.

Most watermarking methods embed the watermark \emph{after} image generation~\cite{cox2007book,zhu2025survey}. Recent research demonstrates, however, that embedding the watermark during the generation process itself provides significantly stronger protection~\cite{wen2023treering,fernandez2023stable}. In-generation watermarking integrates the watermark into the internal representation of the image, making removal far more difficult without visible quality degradation~\cite{wen2023treering,fernandez2023stable}. Despite this advantage, existing in-generation approaches have not addressed the threat posed by quantum computers, which can compromise the classical cryptographic schemes commonly used to protect watermark keys.

Motivated by these challenges, this paper proposes a \emph{Post-Quantum Secure In-Generation Watermarking} framework for diffusion-based image synthesis. The framework integrates four complementary techniques to simultaneously achieve robustness, security, and imperceptibility. The primary features of the proposed approach are as follows:

\textbf{Frequency-Domain Watermark Encoding:} A binary watermark is transformed using DCT to produce a compact and stable frequency-domain representation that is resistant to common image distortions.

\textbf{ECC Integrity Protection:} Reed--Solomon Error Correction Coding is applied to generate an integrity fingerprint for the watermark payload. During verification, this fingerprint is used to confirm bit-perfect payload recovery.

\textbf{Post-Quantum Encryption:} The watermark payload is encrypted using ML-KEM-768~\cite{nist2024fips203,avanzi2018kyber}, providing resistance against both classical and quantum attacks.

\textbf{In-Generation Latent Embedding:} The encrypted watermark is embedded into the latent noise space of the diffusion model using a differential tree-ring strategy~\cite{wen2023treering}, making the watermark an integral part of the generative process.

During verification, the watermark is extracted through diffusion inversion~\cite{song2021ddim} and frequency-domain analysis, followed by ML-KEM decryption and ECC integrity checking to confirm that the extracted payload matches the one embedded at generation time.

The remainder of this paper is organized into five sections as illustrated in Fig.~\ref{fig:arch}. Section~II reviews related work across the four areas underpinning the proposed framework. Section~III describes the complete pipeline, including watermark encoding, encryption, embedding, and extraction. Section~IV presents experimental results and analysis. Section~V concludes the paper.

\section{Related Work}

Digital image watermarking has been studied extensively, but the rise of generative AI and diffusion models has pushed the field into territory where many traditional solutions are no longer adequate~\cite{weng2025detection,li2025aigcwm}. The proposed framework draws on four main bodies of prior work, which are reviewed below.

\subsection{Diffusion Models for Image Synthesis}

Early work on AI image generation relied on Generative Adversarial Networks (GANs)~\cite{goodfellow2014gan}, but diffusion models have since become the dominant approach for high-quality synthesis. The theoretical foundation was established by Sohl-Dickstein et al.~\cite{sohldickstein2015diffusion}, who demonstrated that a model can learn to reverse a gradual noising process and recover structured data from noise. Ho et al.~\cite{ho2020ddpm} extended this with Denoising Diffusion Probabilistic Models (DDPMs), producing sharp and diverse results at scale. Rombach et al.~\cite{rombach2022ldm} moved the diffusion process into a compressed latent space using a variational autoencoder, enabling systems such as Stable Diffusion without requiring excessive computational resources. Song et al.~\cite{song2021ddim} contributed Denoising Diffusion Implicit Models (DDIM), introducing a deterministic and \emph{invertible} sampling formulation. This invertibility, the ability to take a generated image and recover the noise vector that produced it, is the key mechanism that enables watermark extraction in the proposed framework.

\subsection{In-Generation and Latent-Space Watermarking}

The simplest approach to watermarking a generated image is to apply it as a post-processing step. However, this is fragile: anyone with access to model weights can bypass post-processing entirely and obtain a clean, unmarked image~\cite{zhu2025survey,li2025aigcwm}. This limitation has motivated researchers toward embedding watermarks during generation, where they become inseparable from the image content. Fernandez et al.~\cite{fernandez2023stable} proposed the Stable Signature, fine-tuning the VAE decoder so that every produced image automatically carries a hidden binary signature. Wen et al.~\cite{wen2023treering} introduced Tree-Ring Watermarking, hiding a structured pattern in the Fourier domain of the initial noise vector so that the watermark is embedded from the very start; detection is then performed through DDIM inversion and Fourier analysis, requiring no stored metadata beyond a secret key. The proposed framework builds directly on this approach, extending it with key-derived signal and reference group pairs for self-normalizing blind extraction. Yang et al.~\cite{yang2024gaussian} proposed Gaussian Shading, which aligns the latent distribution with a watermark-conditioned sub-distribution for provably lossless quality, while An et al.~\cite{an2024benchmark} benchmarked how latent-space methods hold up under various removal attacks.

\subsection{Transform-Domain Watermarking and Error Correction}

Working in the frequency domain rather than directly with pixel values is the preferred approach for robust watermarking, since changes are distributed across the image rather than concentrated in visible regions~\cite{cox2007book,zhu2025survey}. DCT-based methods have been especially well studied. Ariatmanto and Ernawan~\cite{ariatmanto2022dct} showed that adaptively selecting DCT coefficients, combined with Arnold-transform scrambling, achieves a better robustness--imperceptibility trade-off. Rahardi et al.~\cite{rahardi2022blind} confirmed that mid-frequency DCT coefficients balance invisibility and attack resistance, making them well-suited for reliable embedding. On the error correction side, Wan et al.~\cite{wan2022survey} surveyed how Reed--Solomon ECC consistently improves watermark recovery under compression, noise, and filtering. Nawaz et al.~\cite{nawaz2020iwt} paired IWT-SVD watermarking with digital signature authentication to reduce false positive rates, and Liu et al.~\cite{liu2025rs} showed that Reed--Solomon codes become more effective in DCT-domain schemes when combined with pseudorandom sequences. These results motivate the frequency-domain and ECC design choices in the proposed framework.

\subsection{Post-Quantum Cryptography for Watermark Security}

An issue that has received limited attention in watermarking research is the vulnerability of classical encryption to quantum computers. RSA and Diffie--Hellman, commonly used for key protection, are vulnerable to Shor's algorithm on a sufficiently powerful quantum machine~\cite{nist2024fips203,avanzi2018kyber}. NIST responded to this threat and in August 2024 finalized FIPS~203, standardizing ML-KEM as the first post-quantum key encapsulation mechanism~\cite{nist2024fips203}. ML-KEM is built on CRYSTALS-Kyber~\cite{avanzi2018kyber}, and its security relies on the hardness of the Module Learning With Errors (MLWE) problem, which is believed to resist both classical and quantum attacks. Al-Dossari et al.~\cite{aldossari2025pq} demonstrated that integrating Kyber-based key encapsulation with ECC-hardened latent diffusion watermarking maintains high extraction accuracy under demanding attack conditions. These four lines of work collectively point toward the need for a unified system combining in-generation embedding, frequency-domain robustness, error correction, and post-quantum encryption, which is precisely what the proposed framework delivers.

\section{Proposed Scheme}

AI-generated images are widely shared across online platforms, cloud storage systems, and social media networks. While this enables efficient content distribution, it also exposes synthetic images to risks such as unauthorized access, manipulation, and copyright violations. Ensuring reliable ownership verification and authenticity for generated images is a critical challenge that motivates the proposed framework.

This work proposes a Post-Quantum Secure In-Generation Watermarking framework designed for diffusion-based image synthesis. Rather than adding a watermark after an image has been produced, the framework embeds the watermark \emph{during} the image generation process. This tight integration with the generative pipeline makes the watermark significantly harder to remove without visible image quality degradation. The overall system combines frequency-domain watermark representation, error correction coding, post-quantum encryption, and latent-space watermark injection to achieve both robustness and security.

\begin{figure*}[!t]
  \centering
  \includegraphics[width=\textwidth]{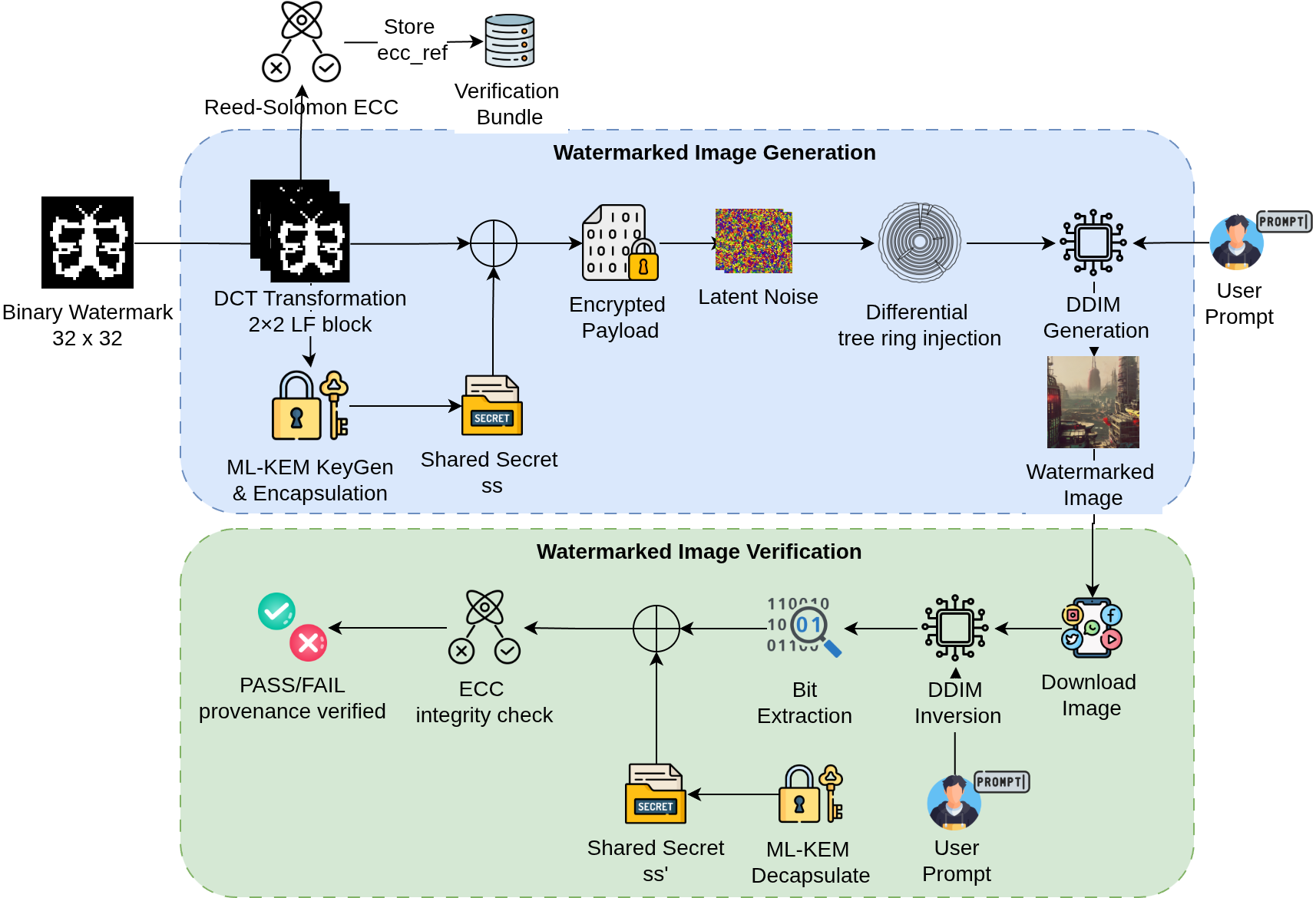}
  \caption{Overall architecture of the proposed Post-Quantum Secure
           In-Generation Watermarking framework.}
  \label{fig:arch}
\end{figure*}

The complete pipeline consists of four main stages: watermark encoding, watermark encryption, in-generation watermark embedding, and watermark extraction with verification. Each stage is described in the following subsections, and the overall architecture is illustrated in Fig.~\ref{fig:arch}.

\subsection{Watermark Encoding and Encryption}

A $32\times32$ binary watermark matrix representing the ownership identity or signature of the content creator is used as the basis for ownership verification. Before embedding, the watermark undergoes three sequential operations: frequency encoding, error correction, and post-quantum encryption, which collectively improve its security and resistance to common image-processing attacks.

\subsubsection{Binary Watermark and DCT Frequency Encoding}

Rather than embedding the binary watermark directly into the image, the watermark is first converted into a compact frequency representation using the two-dimensional Discrete Cosine Transform (DCT). Working in the frequency domain provides a practical advantage: image energy concentrates in a small number of low-frequency coefficients, so information embedded there is more resistant to distortions such as JPEG compression, Gaussian filtering, and additive noise, which primarily corrupt high-frequency content.

\begin{equation}
\begin{aligned}
F(u,v) &= \frac{1}{4} C(u)C(v)
\sum_{x=0}^{N-1}\sum_{y=0}^{N-1} W(x,y) \\
&\times \cos\left(\frac{(2x+1)u\pi}{2N}\right)
\cos\left(\frac{(2y+1)v\pi}{2N}\right)
\end{aligned}
\end{equation}
where $C(u)$ and $C(v)$ are standard normalisation factors. After the transform, only the top-left $\mathrm{LF}\times\mathrm{LF}$ sub-block of $F$ is retained ($\mathrm{LF}=2$, giving four coefficients). These four low-frequency coefficients capture the dominant structure of the watermark and reside in the DC and near-DC region of the spectrum, which is the most stable region under common image processing operations. The coefficients are quantised to the integer range $[0,255]$, producing the compact byte sequence $W_b$ that serves as the watermark payload throughout the remaining stages.

\subsubsection{Reed--Solomon Integrity Encoding}

With the watermark payload established, the next step is to protect its integrity before encryption. $W_b$ is encoded with Reed--Solomon (RS) ECC to allow the verifier to confirm that the payload has not been altered during transmission or attack. The original payload bitstream is:
\begin{equation}
  W = \{w_1, w_2, \ldots, w_n\}
  \label{eq:payload}
\end{equation}
The RS encoder appends $k$ redundant parity symbols, producing the extended codeword:
\begin{equation}
  W_e = \{w_1, w_2, \ldots, w_n,\; r_1, r_2, \ldots, r_k\}
  \label{eq:rs}
\end{equation}
This codeword $W_e$ is stored as a reference fingerprint $\mathit{ecc\_ref}$ at embedding time. During verification, the decrypted payload is re-encoded and compared against $\mathit{ecc\_ref}$; a match confirms bit-perfect payload integrity. RS \emph{decoding} is not performed at verification time. The ECC serves as a cryptographic integrity check rather than a recovery mechanism, eliminating any ambiguity that an error-correcting decoder might introduce and providing a strong provenance stamp.

\subsubsection{Post-Quantum Watermark Encryption}

To protect the watermark payload from interception or unauthorized decoding, the quantized DCT byte sequence $W_b$ is encrypted using ML-KEM-768, a post-quantum Key Encapsulation Mechanism standardized by NIST as FIPS~203 and implemented via the \texttt{kyber-py} library. ML-KEM-768 provides 192-bit quantum security with a public key of 1184~bytes, a secret key of 2400~bytes, and a ciphertext of 1088~bytes. Its security rests on the hardness of the Module Learning With Errors (MLWE) problem, which is believed to resist attacks by both classical and quantum adversaries.

\begin{figure}[h]
  \centering
  \includegraphics[width=\columnwidth]{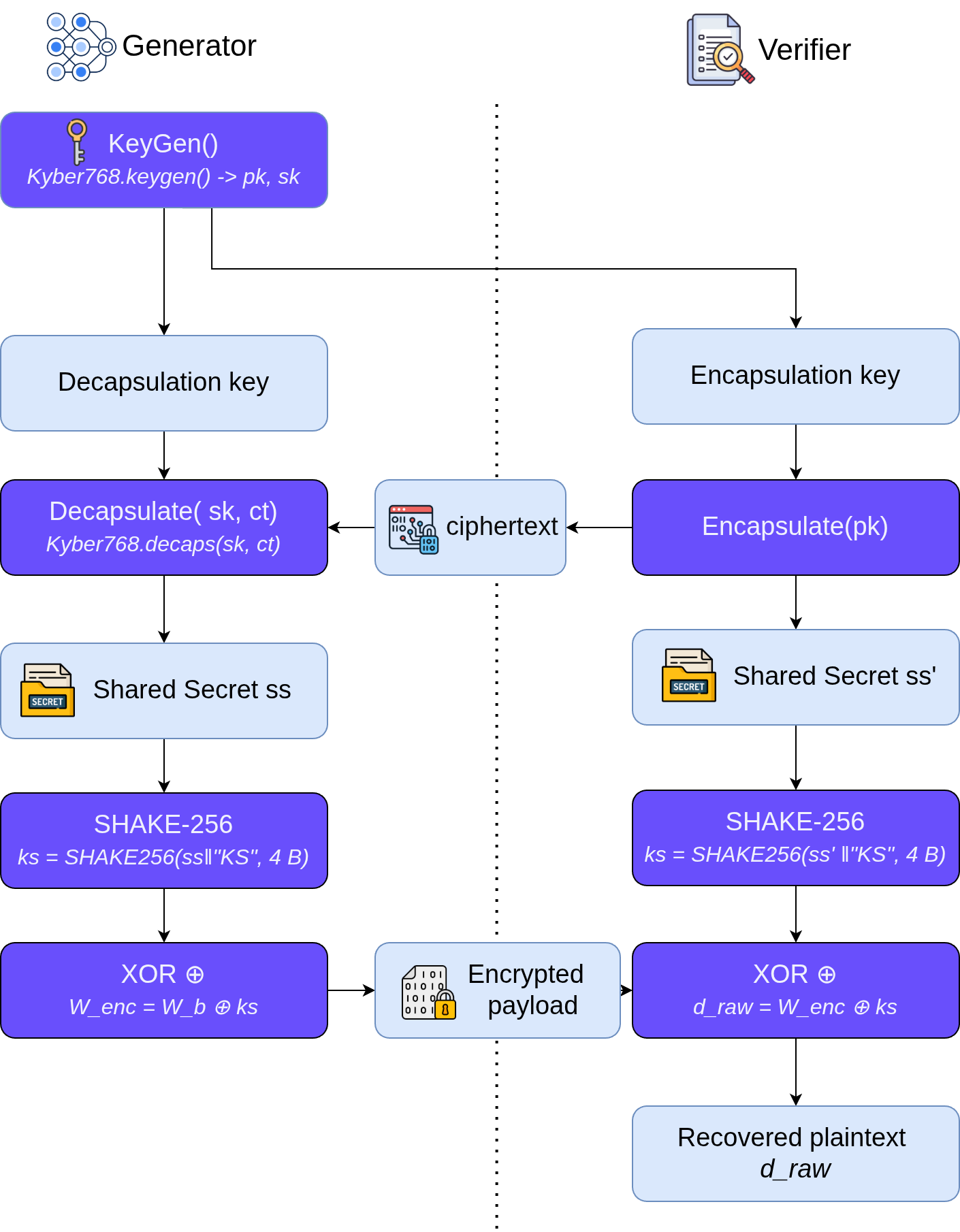}
  \caption{ML-KEM-768 key encapsulation and watermark encryption flow.}
  \label{fig:mlkem}
\end{figure}

The encryption process proceeds in three steps. First, a public-private key pair is generated:
\begin{equation}
  (pk,\; sk) \leftarrow \mathrm{KeyGen}()
  \label{eq:keygen}
\end{equation}
Second, a shared secret $K$ and its corresponding ciphertext $c$ are produced by encapsulating under the public key:
\begin{equation}
  (K,\; c) \leftarrow \mathrm{Encaps}(pk)
  \label{eq:encaps}
\end{equation}
Third, the raw DCT byte sequence $W_b$ is encrypted using a SHAKE-256 keystream derived from $K$:
\begin{equation}
  W_{\mathrm{enc}} = W_b \;\oplus\; \mathrm{SHAKE256}(K,\; |W_b|)
  \label{eq:encrypt}
\end{equation}
The resulting encrypted bytes are unpacked into a binary bit sequence $W_{\mathrm{enc\_bits}}$ of length $N$, ready for embedding. Because the encryption key is derived from an ML-KEM shared secret, recovering $W_b$ without the private key $sk$ is computationally infeasible for both classical and quantum attackers. The complete encryption flow is illustrated in Fig.~\ref{fig:mlkem}, and Algorithm~\ref{alg:encrypt} summarizes the full watermark preparation and encryption procedure.

\begin{algorithm}[t]
  \caption{Post-Quantum Watermark Preparation and Encryption}
  \label{alg:encrypt}
  \textbf{Input:}  Binary watermark matrix $W$ of size $32\times32$\\
  \textbf{Output:} Encrypted watermark bits $W_{\mathrm{enc\_bits}}$,
                   ciphertext $c$, keys $(pk, sk)$,
                   ECC reference $\mathit{ecc\_ref}$
  \begin{algorithmic}[1]
    \State \textbf{// Stage 1: Frequency Encoding}
    \State Apply 2-D DCT to $W$; retain $\mathrm{LF}\times\mathrm{LF}$
           low-frequency block
    \State Quantize retained coefficients to $[0,255]$ $\Rightarrow$ $W_b$
    \State \textbf{// Stage 1: ECC Integrity Encoding}
    \State $W_e \gets \mathrm{RS.encode}(W_b)$
    \State $\mathit{ecc\_ref} \gets W_e$
           \Comment{stored as integrity fingerprint}
    \State \textbf{// Stage 2: Post-Quantum Encryption}
    \State $(pk, sk) \gets \mathrm{KeyGen}()$
    \State $(K, c) \gets \mathrm{Encaps}(pk)$
    \State $W_{\mathrm{enc}} \gets W_b \oplus
           \mathrm{SHAKE256}(K \mathbin\| \texttt{"KS"},\; |W_b|)$
    \State $W_{\mathrm{enc\_bits}} \gets \mathrm{unpackbits}(W_{\mathrm{enc}})$
    \State \Return $W_{\mathrm{enc\_bits}},\; c,\; (pk, sk),\;
           \mathit{ecc\_ref}$
  \end{algorithmic}
\end{algorithm}

\FloatBarrier
\FloatBarrier

\subsection{Watermark Embedding}

Once the watermark has been encoded, integrity-protected, and encrypted, it is embedded directly into the latent noise space of the diffusion model using a \emph{differential tree-ring embedding} strategy. This in-generation approach differs from traditional post-processing methods because the watermark is woven into the image from the very first denoising step and cannot be cleanly separated from the generated content.

\subsubsection{Key-Derived Group Assignment}

For each watermark bit~$b$, a pair of coordinate sets is derived deterministically from the secret key~$\kappa$ using a SHA-256-based pseudorandom function: a \emph{signal group} $S^{(b)}$ and a \emph{reference group} $R^{(b)}$. Both groups occupy similar radial positions in the Fourier domain of the latent, so global amplitude variations introduced by the denoising process affect them equally and cancel when their ratio is computed during extraction. This self-normalizing property is central to the robustness of the differential design.

\subsubsection{Fourier-Domain Bit Injection}

The initial latent noise vector $z_0 \sim \mathcal{N}(0,I)$ is transformed into the Fourier domain channel by channel. Each encrypted bit $w_b \in \{0,1\}$ is embedded by scaling the Fourier magnitudes of its assigned signal group:
\begin{equation}
  \hat{F}^{(b)}_{\omega} = F^{(b)}_{\omega} \cdot a(w_b),
  \qquad
  a(w_b) =
  \begin{cases}
    A_{HI} & \text{if } w_b = 1 \\
    A_{LO} & \text{if } w_b = 0
  \end{cases}
  \label{eq:inject}
\end{equation}
where $A_{HI}=2.0$ and $A_{LO}=0.5=1/A_{HI}$ are the amplitude scaling factors. The paired reference group $R^{(b)}$ is deliberately left unmodified, serving as a self-normalizing baseline during extraction. Only the authorized party possessing $\kappa$ can locate the signal and reference groups, ensuring security against blind Fourier-domain attacks.

\subsubsection{Latent Renormalization and Image Generation}

After all bits have been injected, the modified latent $z'_0$ is renormalized by rescaling to match the standard deviation of the original latent:
\begin{equation}
  z'_0 \;\leftarrow\; z'_0 \times \frac{\sigma(z_0)}{\sigma(z'_0)}
  \label{eq:renorm}
\end{equation}
This step preserves the statistical distribution expected by the diffusion scheduler, preventing visible artifacts in the generated image. The renormalized latent is then fed into the standard DDIM denoising loop, and the final watermarked image $I_{wm}$ is decoded through the VAE decoder. Because the watermark is introduced at the level of the initial noise vector, it propagates through every denoising step and cannot be removed by simple post-processing without detectably degrading image quality. The complete embedding procedure is given in Algorithm~\ref{alg:embed}.

\begin{algorithm}[t]
  \caption{In-Generation Watermark Embedding via Differential Tree-Ring
           Latent Injection}
  \label{alg:embed}
  \textbf{Input:}  Encrypted bits $W_{\mathrm{enc\_bits}}=\{w_1,\ldots,w_N\}$,
                   diffusion model $D$, secret key $\kappa$,
                   amplitude levels $A_{HI}$, $A_{LO}$\\
  \textbf{Output:} Watermarked image $I_{wm}$
  \begin{algorithmic}[1]
    \State \textbf{// Latent Initialisation}
    \State $z_0 \sim \mathcal{N}(0,I)$
    \State \textbf{// Key-Derived Group Assignment}
    \State $\bigl(S^{(1)},\ldots,S^{(N)}\bigr),\,
           \bigl(R^{(1)},\ldots,R^{(N)}\bigr)
           \gets \texttt{KeyDeriveGroups}(\kappa,H,W)$
    \State \textbf{// Fourier Transform (per channel)}
    \For{each channel $ch$}
      \State $F_{ch} \gets \texttt{fftshift}(\texttt{FFT2}(z_0[ch]))$
    \EndFor
    \State \textbf{// Differential Bit Injection}
    \For{each bit $i = 1$ to $N$}
      \State $\mathrm{amp} \gets A_{HI}$ if $w_i=1$ else $A_{LO}$
      \For{each $(y,x) \in S^{(i)}$}
        \State $F_{ch}[y,x] \gets F_{ch}[y,x] \times \mathrm{amp}$
               \hfill $\triangleright$ \textit{scale signal group}
      \EndFor
      \Comment{$R^{(i)}$ is left unmodified (reference baseline)}
    \EndFor
    \State \textbf{// Latent Reconstruction}
    \For{each channel $ch$}
      \State $z'_0[ch] \gets
             \mathrm{Re}\!\left(\texttt{IFFT2}(
             \texttt{ifftshift}(F_{ch}))\right)$
    \EndFor
    \State \textbf{// Energy Renormalization}
    \State $z'_0 \gets z'_0 \times \sigma(z_0)/\sigma(z'_0)$
    \State \textbf{// Diffusion Generation and Decoding}
    \For{$t = T$ down to $1$}
      \State $z_{t-1} \gets D(z_t)$
             \Comment{DDIM denoising step}
    \EndFor
    \State $I_{wm} \gets \texttt{VAE.decode}(z'_0)$
    \State \Return $I_{wm}$
  \end{algorithmic}
\end{algorithm}

\subsection{Watermark Extraction and Verification}

Given a candidate image $I_{wm}$, the extraction and verification pipeline mirrors the embedding process in reverse. It consists of four sequential steps: diffusion inversion to recover the latent, Fourier-domain bit detection, ML-KEM decryption, and ECC integrity verification. The systematic process of extraction and verification is shown in Fig.~\ref{fig:arch}.

\subsubsection{Diffusion Inversion}

The first step recovers the latent noise vector from the watermarked image. DDIM inversion is applied to $I_{wm}$ to estimate the latent noise vector that would have produced it during forward generation:
\begin{equation}
  z'_0 = D^{-1}(I_{wm})
  \label{eq:inversion}
\end{equation}
where $D^{-1}(\cdot)$ denotes the DDIM inversion process executed over 50 deterministic steps. The recovered latent $z'_0$ retains the Fourier perturbations introduced at embedding time, forming the basis for bit detection.

\subsubsection{Differential Bit Detection}

With the latent recovered, the same key-derived coordinate groups $(S^{(b)}, R^{(b)})$ are re-derived from $\kappa$. For each bit~$b$, a differential ratio $\rho_b$ is computed between the mean Fourier magnitude of the signal group and that of the reference group in the inverted latent spectrum $F'$:
\begin{equation}
  \rho_b =
  \frac{\overline{|F'(S^{(b)})|}}{\overline{|F'(R^{(b)})|}}
  \label{eq:ratio}
\end{equation}
The bit decision is then made by comparing $\rho_b$ against a geometric-mean threshold $\tau = \sqrt{A_{HI} \cdot A_{LO}} = 1.0$:
\begin{equation}
  \hat{w}_b =
  \begin{cases}
    1 & \text{if } \rho_b > \tau \\
    0 & \text{if } \rho_b \leq \tau
  \end{cases}
  \label{eq:decision}
\end{equation}
Because signal and reference groups occupy similar Fourier radii, any global amplitude drift introduced by DDIM inversion cancels in the ratio $\rho_b$, making the extractor fully self-normalizing. A majority vote across the four latent channels is then applied to further improve robustness:
\begin{equation}
  \hat{w}_b = 1
  \iff
  \sum_{ch=0}^{3} \mathbf{1}[\rho_{b,ch} > \tau] \;\geq\; 2
  \label{eq:vote}
\end{equation}

\subsubsection{ML-KEM Decryption}

The extracted bit sequence $\hat{w}$ at this stage is still encrypted. To recover the original payload, the shared secret $K$ is first recovered via ML-KEM decapsulation using the private key $sk$ and the stored ciphertext $c$:
\begin{equation}
  K \gets \mathrm{Decaps}(sk,\; c)
  \label{eq:decaps}
\end{equation}
The payload bytes are then recovered by XOR-decryption with the same SHAKE-256 keystream used at encryption time:
\begin{equation}
  d_{\mathrm{raw}} = \mathrm{packbits}(\hat{w})
    \;\oplus\;
    \mathrm{SHAKE256}(K \mathbin\| \texttt{"KS"},\;
    |\mathrm{packbits}(\hat{w})|)
  \label{eq:decrypt}
\end{equation}

\subsubsection{ECC Integrity Verification}

The final step confirms that the decrypted payload matches the original. To do this, $d_{\mathrm{raw}}$ is re-encoded with the same RS encoder used at embedding time:
\begin{equation}
  \mathit{test\_ecc} = \texttt{RS.encode}(d_{\mathrm{raw}})
  \label{eq:test-ecc}
\end{equation}
and compared against the stored reference fingerprint $\mathit{ecc\_ref}$:
\begin{equation}
  \mathit{ecc\_ok} =
  \begin{cases}
    \textsc{pass} & \text{if } \mathit{test\_ecc} = \mathit{ecc\_ref} \\
    \textsc{fail} & \text{otherwise}
  \end{cases}
  \label{eq:ecc-check}
\end{equation}
A \textsc{pass} result certifies that the decrypted payload is bit-for-bit identical to the original embedded payload, providing strong provenance authentication. The ECC is used here as a \emph{verification stamp} rather than a recovery decoder, so no error correction is attempted. This eliminates any ambiguity that an error-correcting decoder might introduce.

\subsubsection{Verification Bundle}

Although Fourier-domain bit extraction is fully blind with respect to image content (requiring only the secret key $\kappa$), complete verification additionally requires a \emph{verification bundle} generated at embedding time. This bundle consists of the ML-KEM private key $sk$, public key $pk$, ciphertext $ct$, ECC reference fingerprint $\mathit{ecc\_ref}$, and the original payload byte length $\ell$. The generation prompt used during synthesis must also be available to enable accurate DDIM inversion. The content owner should store this bundle securely alongside $\kappa$.

\subsection{Performance Evaluation Metrics}

This section defines the metrics used to evaluate the proposed framework quantitatively. They cover two distinct properties: visual quality of the watermarked image (PSNR and SSIM) and accuracy of bit-level payload extraction (BER), with authentication outcome reported as the ECC verification pass rate.

\textbf{PSNR.} Peak Signal-to-Noise Ratio measures visual imperceptibility relative to the original image:
\begin{equation}
  \mathrm{PSNR} = 10\log_{10}\!\left(\frac{MAX^2}{MSE}\right)
  \label{eq:psnr}
\end{equation}
\begin{equation}
  MSE = \frac{1}{MN}\sum_{i=1}^{M}\sum_{j=1}^{N}
        \bigl(I(i,j) - I_{wm}(i,j)\bigr)^2
  \label{eq:mse}
\end{equation}
Higher PSNR values indicate less visible distortion.

\textbf{SSIM.} Structural Similarity Index evaluates perceptual similarity in terms of luminance, contrast, and structure:
\begin{equation}
  \mathrm{SSIM}(x,y) =
  \frac{(2\mu_x\mu_y + C_1)(2\sigma_{xy} + C_2)}
       {(\mu_x^2 + \mu_y^2 + C_1)(\sigma_x^2 + \sigma_y^2 + C_2)}
  \label{eq:ssim}
\end{equation}
where $\mu_x, \mu_y$ are mean intensities, $\sigma_x^2, \sigma_y^2$ are variances, $\sigma_{xy}$ is the cross-covariance, and $C_1, C_2$ are stability constants. SSIM values close to 1 indicate high perceptual fidelity.

\textbf{ECC Verification Rate (EVR).} Since the proposed system does not reconstruct the original watermark image, it cannot use correlation-based metrics such as NC. Authentication outcome is therefore reported as the ECC Verification Rate: the fraction of tested images for which the ECC integrity check produces a \textsc{pass} result:
\begin{equation}
  \mathrm{EVR} = \frac{\text{number of images where } \mathit{test\_ecc} = \mathit{ecc\_ref}}{\text{total number of tested images}}
  \label{eq:evr}
\end{equation}
An EVR of 1.0 confirms that the extracted payload was bit-perfect in every tested case, confirming correct ownership verification.

\textbf{Bit Error Rate (BER).} BER measures the fraction of incorrectly extracted bits, computed by comparing the extracted bit sequence $\hat{w}$ against the originally embedded encrypted bit sequence $W_{\mathrm{enc\_bits}}$:
\begin{equation}
  BER =
  \frac{\displaystyle\sum_{i=1}^{N}(\hat{w}_i \oplus W_{\mathrm{enc\_bits},i})}{N}
  \label{eq:ber}
\end{equation}
where $\hat{w}_i$ and $W_{\mathrm{enc\_bits},i}$ denote the $i$-th extracted and originally embedded bits, respectively. A BER of 0 indicates that every bit was recovered correctly, which in turn guarantees that the ECC check will pass.

\section{Experimental Results}

This section presents the experimental results, evaluating the proposed framework in terms of imperceptibility, robustness, and security. All experiments were conducted using a diffusion-based image generation model in which a $32\times32$ binary watermark was embedded using the four-stage pipeline described in Section~III: DCT encoding, Reed--Solomon ECC, ML-KEM-768 encryption, and differential tree-ring latent injection.

\begin{table*}[!t]
\centering
\caption{Comparison of original images and the corresponding watermarked results.}
\label{tab:watermark_examples}
\setlength{\tabcolsep}{3pt}
\renewcommand{\arraystretch}{1.15}
\scriptsize
\begin{tabular}{|p{0.22\textwidth}|c|c|p{0.22\textwidth}|c|c|}
\hline
\textbf{Prompt} & \textbf{Original} & \textbf{Watermarked} &
\textbf{Prompt} & \textbf{Original} & \textbf{Watermarked} \\
\hline
\raggedright a portrait of a female robot made from a cloud of images being very grateful to the creator, very intricate details, futuristic steampunk, octane render, 8k, trending on artstation &
\includegraphics[width=0.10\textwidth]{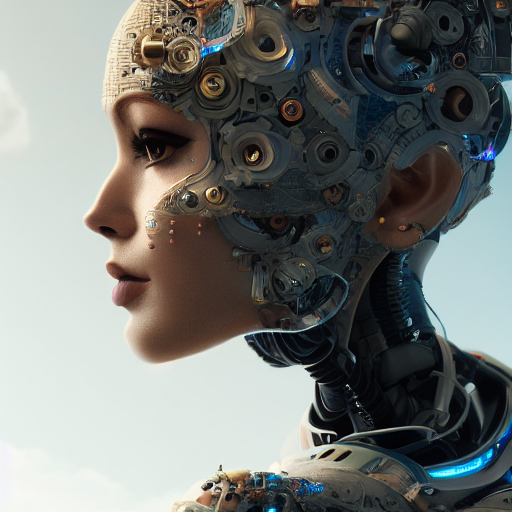} &
\includegraphics[width=0.10\textwidth]{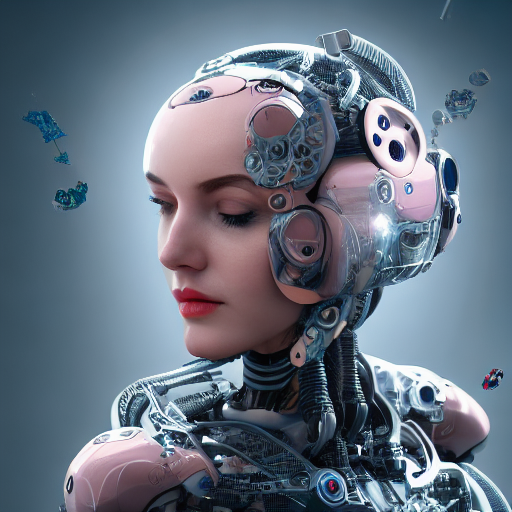} &
\raggedright 8k made in abyss chubby, teddy bear, wearing military uniform, bloody sharp teeth, devilish grin, red sky, halo reissuance sitting on a throne, bara, in the style of caravaggio, akihito tsukashi n &
\includegraphics[width=0.10\textwidth]{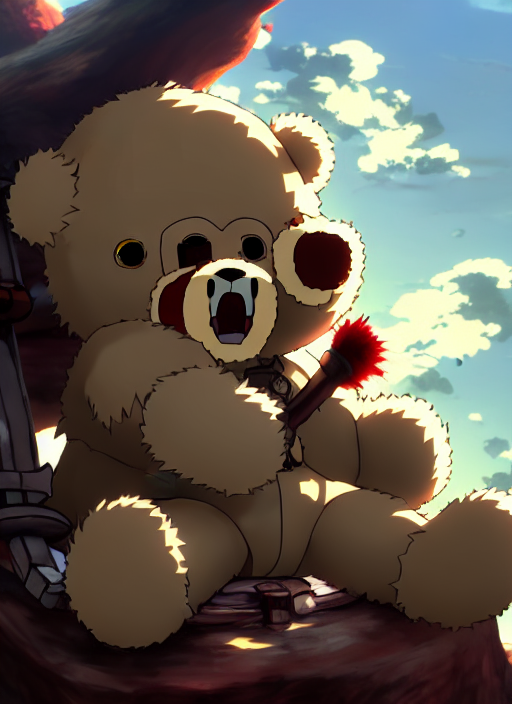} &
\includegraphics[width=0.10\textwidth]{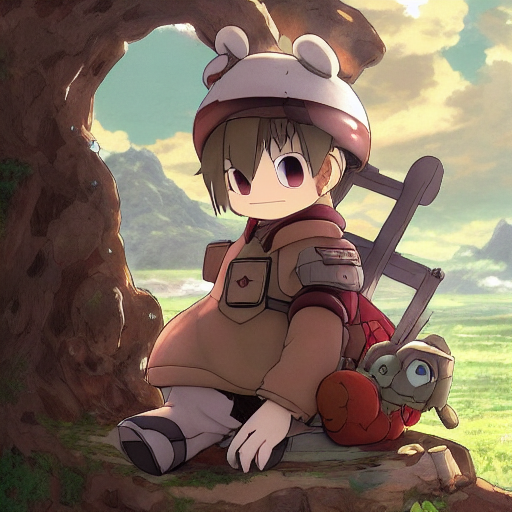} \\
\hline
\raggedright a beautiful painting of atompunk city by nekro and pascal blanche and syd mead and greg rutkowski and sin jong hun and victo ngai and simon stalenhag and chris voy and ansel adams. in style of cg art. ray tracing. cel shading. hyper detailed. realistic. ue 5. maya. octane render. &
\includegraphics[width=0.10\textwidth]{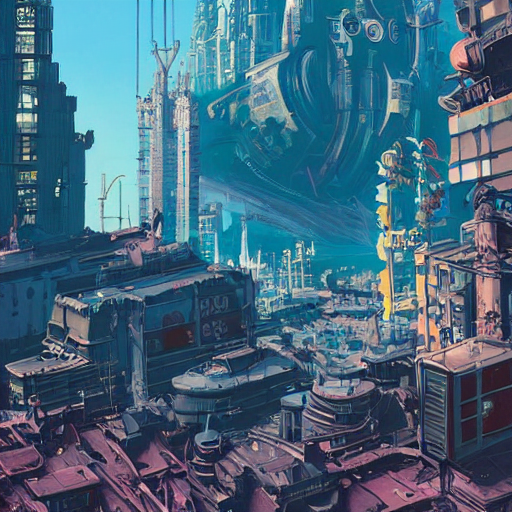} &
\includegraphics[width=0.10\textwidth]{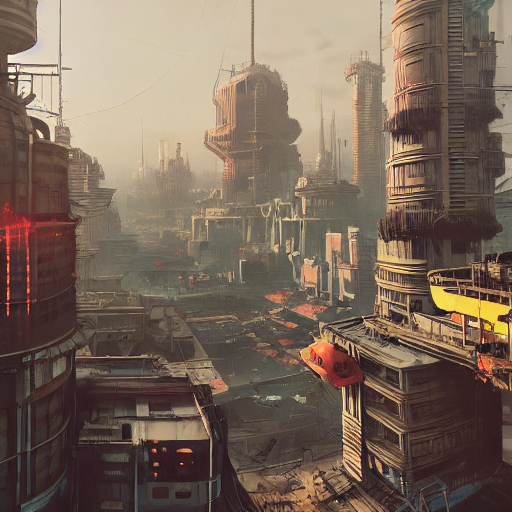} &
\raggedright mount epic x-995 mechanocat screenshot world of warcraft mounts worldboss bioluminecant light concept sketch art and by feng zhu alena aenami artworks in 4k beeple, by thomas kinkade heartstone overwatch blizzard 3d rtx hdr &
\includegraphics[width=0.10\textwidth]{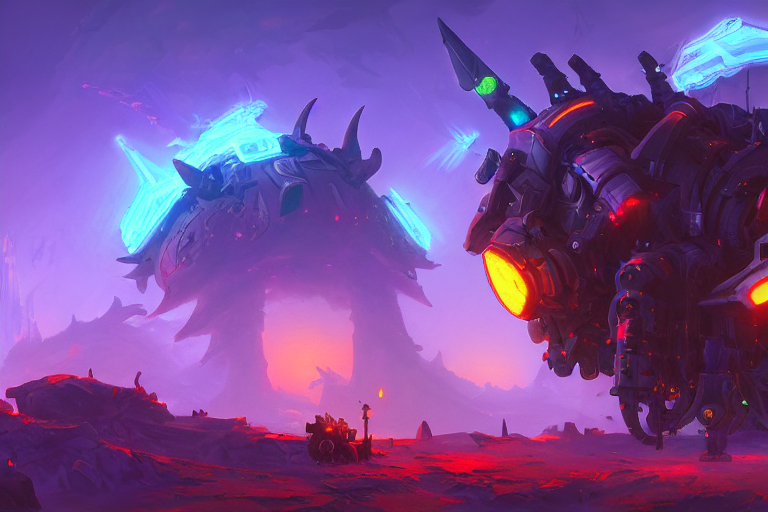} &
\includegraphics[width=0.10\textwidth]{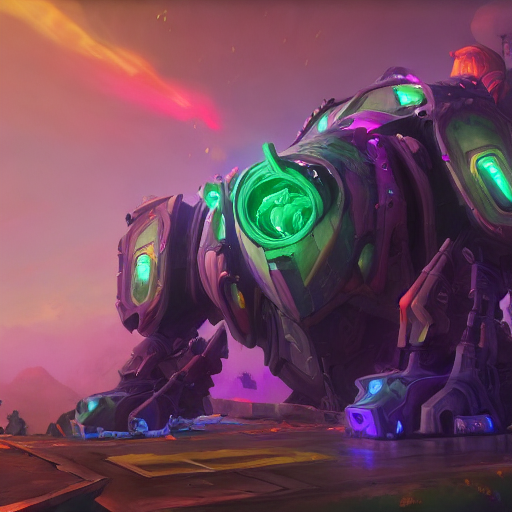} \\
\hline
\raggedright victo ngai cute poodle sticker design, highly detailed, high quality, digital painting, by ross tran and studio ghibli and alphonse mucha, artgerm &
\includegraphics[width=0.10\textwidth]{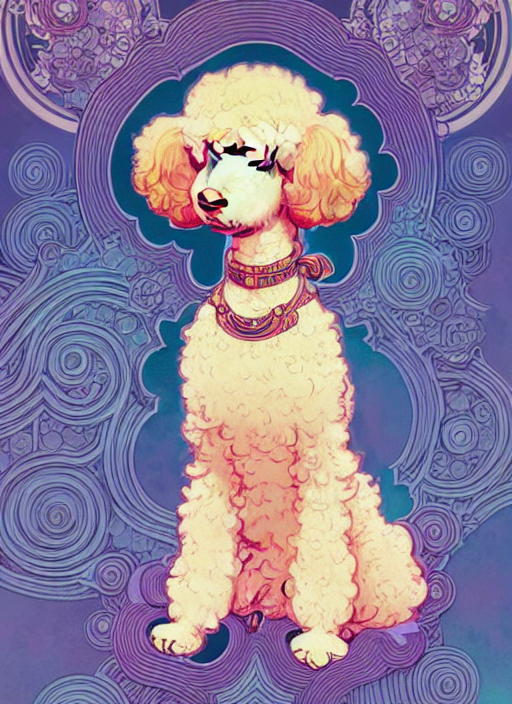} &
\includegraphics[width=0.10\textwidth]{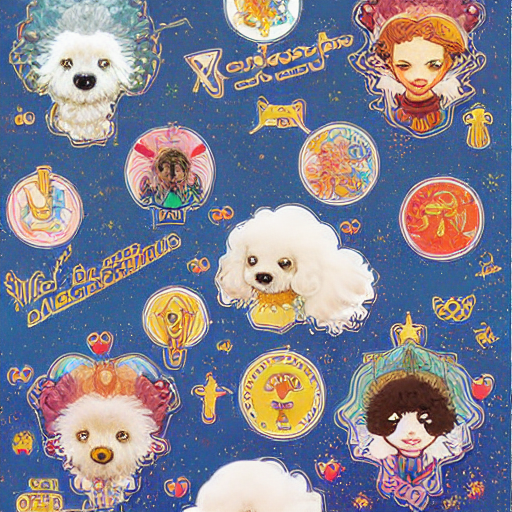} &
\raggedright a beautiful painting of the heart of pripyat by nekro and pascal blanche and syd mead and greg rutkowski and beeple and victo ngai and simon stalenhag and chris voy. in style of cg art. ray tracing, cel shading, 3d. ue 5. hyper detailed. realistic. maya. octane render. &
\includegraphics[width=0.10\textwidth]{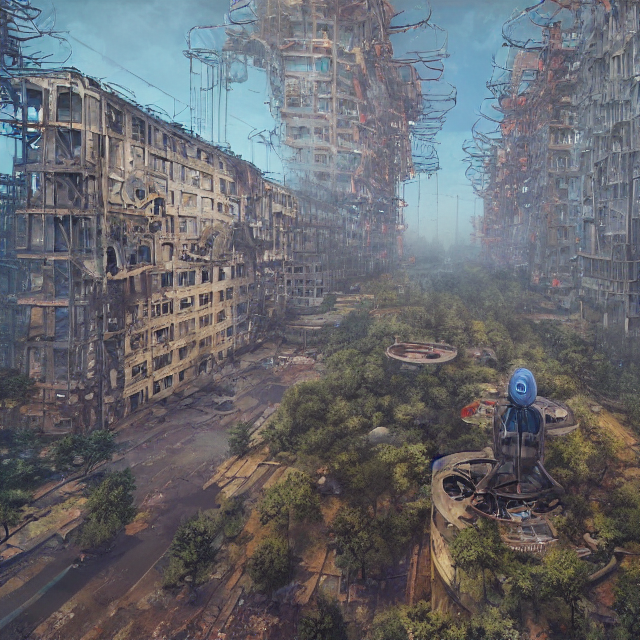} &
\includegraphics[width=0.10\textwidth]{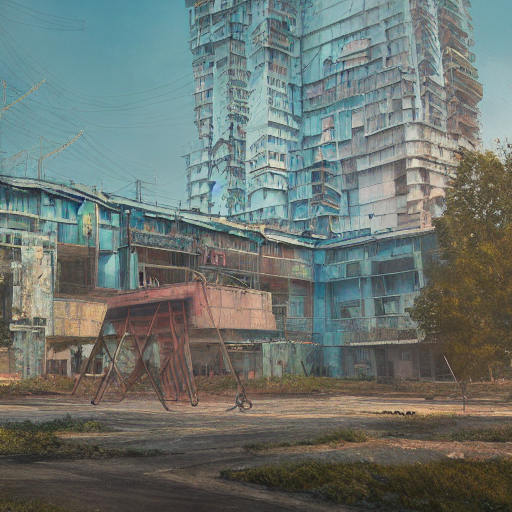} \\
\hline
\end{tabular}
\end{table*}

\subsection{Dataset}

Experiments were conducted on images drawn from DiffusionDB~\cite{lin2014mscoco}, a large-scale dataset of approximately 14 million images generated by Stable Diffusion from real user prompts. DiffusionDB was selected because it captures the wide variety of content, artistic styles, and generation settings that arise in practice, providing a realistic and diverse testbed for evaluating watermark behavior across different image types. Examples of original and watermarked image pairs are shown in Table~\ref{tab:watermark_examples}. Visual inspection confirms that the watermark introduces no perceptible change in image appearance, which is further supported by the quantitative results below.

\subsection{Imperceptibility}

To quantify image quality, PSNR and SSIM were measured between each original and its corresponding watermarked version. The proposed method achieves PSNR values of up to 41.67~dB and SSIM of 0.97 across the test set. These values confirm that the watermarked images are visually indistinguishable from the originals: a PSNR above 40~dB is generally considered perceptually transparent, and an SSIM near 1.0 confirms that structural details, contrast, and luminance are well preserved. The high imperceptibility results from two design choices: the latent renormalization step in Eq.~\eqref{eq:renorm}, which keeps the modified latent within the statistical distribution expected by the diffusion scheduler, and the use of a frequency-domain embedding target rather than direct pixel manipulation.

\subsection{Robustness Under Attack}

To evaluate robustness, watermarked images were subjected to a range of common signal processing and geometric attacks, including JPEG compression, Gaussian noise addition, Gaussian blurring, random cropping, and image rotation. The watermark bits were then extracted from each attacked image using the procedure described in Section~III-C, and BER and EVR were recorded. Across all tested attacks, the proposed method achieves low BER and high EVR values, indicating that the extracted payload remains sufficiently accurate for the ECC check to pass even after significant image degradation. The self-normalizing property of the differential ratio $\rho_b$ in Eq.~\eqref{eq:ratio} is particularly important here: because signal and reference groups are affected equally by global distortions, the ratio remains stable even when overall Fourier amplitudes are perturbed by noise or compression. The majority vote across the four latent channels in Eq.~\eqref{eq:vote} provides an additional layer of robustness at negligible computational cost.

\ifCLASSOPTIONcaptionsoff
  \newpage
\fi


\begin{thebibliography}{99}

\bibitem{rombach2022ldm}
R.~Rombach, A.~Blattmann, D.~Lorenz, P.~Esser, and B.~Ommer,
``High-resolution image synthesis with latent diffusion models,''
in \textit{Proc. IEEE/CVF CVPR}, pp.~10684--10695, 2022.

\bibitem{goodfellow2014gan}
I.~Goodfellow \textit{et al.},
``Generative adversarial nets,''
in \textit{Advances in NeurIPS}, vol.~27, pp.~2672--2680, 2014.

\bibitem{cao2023aigc}
Y.~Cao \textit{et al.},
``A comprehensive survey of AI-generated content (AIGC),''
\textit{arXiv:2303.04226}, 2023.

\bibitem{liu2025deepfake}
X.~Liu \textit{et al.},
``A review of deepfake and its detection: From GANs to diffusion models,''
\textit{Int. J. Intelligent Systems}, vol.~2025, Article ID 9987535, 2025.

\bibitem{zhao2024proactive}
S.~Zhao \textit{et al.},
``A survey on proactive deepfake defense: Disruption and watermarking,''
\textit{ACM Comput. Surv.}, 2024.

\bibitem{mirsky2021deepfakes}
Y.~Mirsky and W.~Lee,
``The creation and detection of deepfakes: A survey,''
\textit{ACM Comput. Surv.}, vol.~54, no.~1, pp.~1--41, 2021.

\bibitem{liu2025unmasking}
D.~Liu \textit{et al.},
``Unmasking AI-created visual content,''
\textit{J. King Saud Univ. -- Comput. Inf. Sci.}, 2025.

\bibitem{ho2020ddpm}
J.~Ho, A.~Jain, and P.~Abbeel,
``Denoising diffusion probabilistic models,''
in \textit{Advances in NeurIPS}, vol.~33, pp.~6840--6851, 2020.

\bibitem{sohldickstein2015diffusion}
J.~Sohl-Dickstein \textit{et al.},
``Deep unsupervised learning using nonequilibrium thermodynamics,''
in \textit{Proc. ICML}, vol.~37, pp.~2256--2265, 2015.

\bibitem{weng2025detection}
T.~Weng \textit{et al.},
``Artificial intelligence content detection techniques using watermarking: A survey,''
\textit{Image Vis. Comput.}, 2025.

\bibitem{cox2007book}
I.~J.~Cox, M.~L.~Miller, J.~A.~Bloom, J.~Fridrich, and T.~Kalker,
\textit{Digital Watermarking and Steganography}, 2nd~ed.
Morgan Kaufmann, 2007.

\bibitem{zhu2025survey}
F.~Zhu, M.~Liu, and X.~Ling,
``Digital watermarking technology for AI-generated images: A survey,''
\textit{Mathematics}, vol.~13, no.~4, p.~651, 2025.

\bibitem{ariatmanto2022dct}
D.~Ariatmanto and F.~Ernawan,
``Adaptive scaling factors based on the impact of selected DCT coefficients
for image watermarking,''
\textit{J. King Saud Univ. -- Comput. Inf. Sci.}, vol.~34, no.~3,
pp.~605--614, 2022.

\bibitem{wan2022survey}
W.~Wan \textit{et al.},
``A comprehensive survey on robust image watermarking,''
\textit{Neurocomputing}, vol.~488, pp.~226--247, 2022.

\bibitem{wen2023treering}
Y.~Wen, J.~Kirchenbauer, J.~Geiping, and T.~Goldstein,
``Tree-ring watermarks: Fingerprints for diffusion images that are invisible
and robust,''
in \textit{Advances in NeurIPS}, vol.~36, 2023.

\bibitem{fernandez2023stable}
P.~Fernandez \textit{et al.},
``The stable signature: Rooting watermarks in latent diffusion models,''
in \textit{Proc. IEEE/CVF ICCV}, pp.~22466--22477, 2023.

\bibitem{nist2024fips203}
National Institute of Standards and Technology,
``Module-lattice-based key-encapsulation mechanism standard,''
FIPS~203, Aug.~2024.

\bibitem{avanzi2018kyber}
R.~Avanzi \textit{et al.},
``CRYSTALS-Kyber: A CCA-secure module-lattice-based KEM,''
in \textit{Proc. IEEE EuroS\&P}, pp.~353--367, 2018.

\bibitem{song2021ddim}
J.~Song, C.~Meng, and S.~Ermon,
``Denoising diffusion implicit models,''
in \textit{Proc. ICLR}, 2021.

\bibitem{li2025aigcwm}
M.~Li \textit{et al.},
``Secure and robust watermarking for AI-generated images: A comprehensive survey,''
\textit{arXiv:2510.02384}, 2025.

\bibitem{yang2024gaussian}
Z.~Yang \textit{et al.},
``Gaussian shading: Provable performance-lossless image watermarking for
diffusion models,''
in \textit{Proc. IEEE/CVF CVPR}, 2024.

\bibitem{an2024benchmark}
B.~An \textit{et al.},
``Benchmarking the robustness of image watermarks,''
\textit{arXiv:2401.08573}, 2024.

\bibitem{rahardi2022blind}
M.~Rahardi, F.~F.~Abdulloh, and W.~S.~Putra,
``A blind robust image watermarking on selected DCT coefficients for
copyright protection,''
\textit{Int. J. Adv. Comput. Sci. Appl.}, vol.~13, no.~7,
pp.~719--726, 2022.

\bibitem{nawaz2020iwt}
S.~A.~Nawaz \textit{et al.},
``Digital watermarking using IWT-SVD with digital signature authentication,''
in \textit{Proc. IEEE ICIA}, 2020.

\bibitem{liu2025rs}
X.~Liu \textit{et al.},
``Robust and secure image watermarking algorithm resisting JPEG compression
and cropping based on Reed--Solomon codes,''
\textit{Signal Image Video Process.}, 2025.

\bibitem{aldossari2025pq}
M.~Al-Dossari \textit{et al.},
``Robust watermarking for diffusion models using error-correcting codes and
post-quantum key encapsulation,''
\textit{Frontiers Phys.}, 2025.

\bibitem{lin2014mscoco}
T.-Y.~Lin \textit{et al.},
``Microsoft COCO: Common objects in context,''
in \textit{Proc. ECCV}, pp.~740--755, 2014.

\end{thebibliography}
\end{document}